\documentclass[a4paper,11pt]{article}
\pdfoutput=1
\usepackage{jheppub}

\usepackage{slashed}
\usepackage{amsthm}

\newcommand{\BE}{\begin{equation} \begin{array}{c}}
\newcommand{\EE}{\end{array}\end{equation}}

\newcommand{\BT}{\begin{theorem}}
\newcommand{\ET}{\end{theorem}}

\newcommand{\NN}{\mathbb{N}}

\newcommand{\CC}{\mathbb{C}}

\newtheorem{theorem}{Theorem}

\newcommand{\Tr}{\mathrm{Tr}}
\newcommand{\STr}{\mathrm{STr}}
\newcommand{\Ber}{\mathrm{Ber}}
\newcommand{\sldeux}{\mathfrak{sl}(2)}
\newcommand{\sldu}{\mathfrak{sl}(2/1)}
\newcommand{\slmn}{\mathfrak{sl}(m/n)}
\newcommand{\g}{\mathfrak{g}}
\newcommand{\s}{\mathfrak{s}}

\newcommand{\DET}{\widetilde{\det}}

\date{\today }

\title{The ordinary determinant of a supergroup and the triangle anomalies}

\author[a]{Jean Thierry-Mieg}

\affiliation[a]{
  National Library of Medicine, National Institutes of Health, \\
  8600 Rockville Pike, Bethesda MD20894, U.S.A.
}
\emailAdd{mieg@ncbi.nlm.nih.gov}

\abstract{
We construct the ordinary determinant $\det_R$, not the Berezinian, of the
supergroup of $\slmn$ in a finite dimensional representation $R$.  We define
it as the Leibniz determinant on the body and as $\exp\Tr\log$ on
the nilpotent soul of the supergroup.  This ordinary determinant
is a character if and only if $\Tr_R(Y)=0$, where $Y$ generates the center of
the even subalgebra, and then $\det_R=1$.  On direct sums of Kac modules of
$\sldu$, the same condition is equivalent to the vanishing of the cubic
super-Casimir tensor and to the cancellation of all triangle anomalies.
Leptons and quarks satisfy $\Tr_R(Y)=0$.  The Bouchiat--Iliopoulos--Meyer mechanism is
thus promoted to a geometric integrability condition on the determinant of the
supergroup, realizing our conjecture that the anomalies of the standard model
play a role in the exponentiation of the $\sldu$ superalgebra.
}

\notoc
\begin{document}
\maketitle
\flushbottom

\section{Introduction and results}
\label{sec:intro}

In a simple Lie--Kac superalgebra \cite{Kac1977} all supertraces vanish, so
the Berezinian $\Ber=\exp\STr\log$ \cite{Berezin1987} of the supergroup is
identically one.  We study instead the ordinary determinant.  It requires
matrices, hence a representation $R$, and we shall see that its
multiplicativity depends on $R$.  This may explain why, despite several
elegant constructions of determinants for matrices with non-commuting entries
\cite{Dieudonne1943,KantorTrishin1994,Szigeti1997}, the ordinary determinant
of a supergroup representation has, to our knowledge, not yet been
systematically considered.  Our definition is independent of any ordering of
the rows and columns and of the topology of the supergroup.

\paragraph{Results.}
For $\slmn$, $\det_R$ is a character if and only if $\Tr_R(Y)=0$, and it is
then trivial (Theorem~\ref{thm:det}).  On finite direct sums of Kac modules
of $\sldu$ (Theorems~\ref{thm:det}--\ref{thm:qft}),
\BE
\Tr_R(Y)=0
\;\Leftrightarrow\;\det\nolimits_R\ \hbox{is a character}
\;\Leftrightarrow\; C_{ABC}|_R=0
\;\Leftrightarrow\;\hbox{no triangle anomaly},
\label{eq:main}
\EE
where $C_{ABC}$ is the cubic super-Casimir tensor.  One family of leptons and
quarks forms such a sum with $\Tr_R(Y)=0$.

\paragraph{The problem: a $2\times2$ plaquette.}
In the defining representation of $\mathfrak{sl}(1/1)$, take two
anticommuting Grassmann parameters and consider the matrices
\BE
\label{eq:toy}
f=\begin{pmatrix}1&\theta_1\\0&1\end{pmatrix},\qquad
g=\begin{pmatrix}1&0\\\theta_2&1\end{pmatrix},\qquad
f^{-1}=\begin{pmatrix}1&-\theta_1\\0&1\end{pmatrix},\qquad
g^{-1}=\begin{pmatrix}1&0\\-\theta_2&1\end{pmatrix},\qquad
\\
\\
fgf^{-1}g^{-1} =\begin{pmatrix}1+\theta_1\theta_2&0\\0&1+\theta_1\theta_2&0\end{pmatrix}.
\EE
The plaquette $fgf^{-1}g^{-1}$ has commuting entry. Its ordinary determinant
is non ambiguous and not equal to 1: $det(fgf^{-1}g^{-1})=1+2\theta_1\theta_2$.
However the four terms  $f,g,f^{-1},g^{-1}$ have determinant 1.
Therefore no function which agrees with the ordinary determinant on matrices
with commuting entries is multiplicative. Our aim is to relate this obstruction to the
Adler--Bell--Jackiw anomalies \cite{Adler1969,BellJackiw1969} of the
associated quantum field theory.

\section{Body and soul}
\label{sec:body}

Let $\g=\g_0\oplus\g_1=\slmn$, $m,n\geq1$.  Then
$\g_0=[\g_0,\g_0]\oplus\CC\,Y$, and we call $c_Y(X)$ the coefficient of $Y$
in $X\in\g_0$.  Let $R$ be a finite dimensional representation, possibly
indecomposable; $R(\g_0)$ is block diagonal in the grading and $R(\g_1)$ is
block off-diagonal.  Let $\Lambda=\Lambda_{\bar0}\oplus\Lambda_{\bar1}$ be a
Grassmann algebra with at least two generators and $\beta:\Lambda\to\CC$ the
body projector, which sets all $\theta$ to zero.  The dressed algebra
\cite{BerezinKac1970,Berezin1987}
$\Lambda_{\bar0}\otimes\g_0\oplus\Lambda_{\bar1}\otimes\g_1$, where the
Grassmann parameters commute with the matrices of $R$, closes under ordinary
commutators, for instance
$[\theta_1\mu_1,\theta_2\mu_2]=\theta_1\theta_2\{\mu_1,\mu_2\}$ for odd
$\mu_1,\mu_2$.

The \emph{soul} algebra
$\s=\Lambda^+_{\bar0}\otimes\g_0\oplus\Lambda_{\bar1}\otimes\g_1$, where
$\Lambda^+_{\bar0}=\Lambda_{\bar0}\cap\ker\beta$, is nilpotent.  Hence the
Baker--Campbell--Hausdorff--Dynkin series \cite{Dynkin1947} is finite,
$S=\exp R(\s)$ is a group, and $s\in S$ has a unique polynomial
logarithm.  The \emph{body} $B$ is the connected group of complex matrices generated by
$\exp R(\g_0)$.  Since $B$ normalizes $S$, the supergroup is the semi-direct
product\cite{DeWitt1984}
\BE
G=S\rtimes B,\qquad S \cap B = 1,\qquad \forall g \in G, \;\;\exists! s \in S : g=s\,b,\qquad b=\beta(g).
\label{eq:semidirect}
\EE
Its even subgroup is $G^0=S_0\rtimes B$, with
$S_0=\exp\big(\Lambda^+_{\bar0}\otimes R(\g_0)\big)$.

\section{The determinant}
\label{sec:det}

Using \eqref {eq:semidirect}, we look for $\DET_R(g)=\DET_R(sb)=\det^S_R(s)\,\det^B_R(b)$.  On the body, an ordinary
complex group, we use the ordinary Leibniz determinant $\det^B_R(b):=\det_R(b)$.
On the soul we define $\det^S_R(s):=\exp(\Tr(\log(s)))$.
\BE
  \DET_R(g) := \exp(\Tr_R\log s)\,\det_R(b).
\label{eq:def}
\EE
On the body, $\det_R(b)$ is well defined for all topologies.
On the soul $\exp \Tr \log$ is a finite invertible polynomial.
A contrario, the Leibniz formula fails on the soul \eqref{eq:toy},
and logarithms may be multivalued on the body.

\begin{theorem}[Determinant]\label{thm:det}
Let $\g=\slmn$.
\begin{itemize}
\item[(i)] For every $s\in S$, $\Tr_R\log s=\ell(s)\,\Tr_R(Y)$, where
$\ell(s)\in\Lambda^+_{\bar0}$ is computed from the structure constants alone:
only $\Tr_R(Y)$ depends on the module $R$.
\item[(ii)] If $\Tr_R(Y)=0$, then $\DET_R(g)=1$ for all $g\in G$.
\item[(iii)] If $\Tr_R(Y)=0$, $\DET$ is a homomorphism $\DET(gh)=\DET(g)\DET(h)$.
\item[(iv)] If $\Tr_R(Y)\neq0$, $\DET$ is not a character.
\end{itemize}
\end{theorem}

\begin{proof}
(i) Commutators are traceless and odd matrices are off-diagonal, hence
$\Tr_R(X)=c_Y(X_0)\,\Tr_R(Y)$ for every $X$ in the dressed algebra, $X_0$
being its even part.  By the finite BCH series, $\log s$ is a sum of nested
commutators computed in the abstract dressed algebra, and
$\ell(s)=c_Y\big((\log s)_0\big)$.
(ii) On the soul, (i) $\Rightarrow \;\det^S_R(s)=1$. On the body $\Tr_R(\g_0)=0\;\Rightarrow\;\det^B_R(b)=1$ is classical.
(iii) By (ii), $\DET_R(g)=1 \Rightarrow$ (iii)
(iv) Since $\{\g_1,\g_1\}$ spans $\g_0$, $\exists i,j \;\in\;\g_1\;:c_Y(\{i,j\}) \neq 0$.
Using $(i,j)$, the BCH series gives
\BE
e^{\theta_1\,i}\,e^{\theta_2\,j}\,e^{-\theta_1\,i}\,e^{-\theta_2\,j}
=e^{\{i,j\}\theta_1\theta_2}\;\in G^0,
\label{eq:plaquette}
\EE
of ordinary determinant $1+c_Y(\{i,j\})\,\theta_1\theta_2\,\Tr_R(Y)\neq1$, which differes from $1$ if
$\Tr(Y)\neq 0$ whereas  each of the four factors has determinant 1.
So $\DET_R$ is not a homomorphism for the multiplication, i.e.\ not a
character. In the counterexample \eqref{eq:toy}, $\Tr(Y)=2$. 
\end{proof}

In the language of Harish-Chandra pairs, a character of the
supergroup is a character of $B$ whose differential vanishes on
$\{\g_1,\g_1\}$; for $\det_R$ this is the condition $\Tr_R(Y)=0$,
so there is no contradiction.

Highlight 1: (i) separates the variables: $\ell(s)$ only depends on the structure constants,
$\Tr_R(Y)$ is additive over $R$, this makes the obstruction additive over composite modules.

\section{The cubic super-Casimir tensor of $\sldu$}
\label{sec:casimir}

Let $(h,e,f)$ span $\sldeux$, $Y$ the even centre and $u,v,w,x$
be odd generators with
$\{u,v\}=\tfrac12(h+Y)$, $[Y,u]=u$, $[Y,v]=-v$.  The Kac module $K(a,b)$,
$a\in\NN$, $b\in\CC$, has dimension $4(a+1)$
\cite{Kac1977,SNR1977}; explicit matrices are given in \cite{SNR1977} and, for
the quartets $a=0$, in \cite{TM2020}.  Set $y=2b-a$.
It splits into four floors,
irreducible under the even subalgebra, with $\sldeux$ labels
$(a,\,a{+}1,\,a{-}1,\,a)$, hypercharges $(y,\,y{-}1,\,y{-}1,\,y{-}2)$ and
grading $\chi=(-1,+1,+1,-1)$.  With $\STr(\,\cdot\,)=\Tr(\chi\,\cdot\,)$,
\BE
\Tr_{K(a,b)}(Y)=4(a+1)(y-1),\qquad \STr_{K(a,b)}(Y)=0.
\label{eq:TrY}
\EE
The cubic super-Casimir tensor is
$C_{ABC}=\tfrac12\STr\big(\mu_A[\![\mu_B,\mu_C]\!]\big)$,
where $[\![\ ,\ ]\!]$ is the anticommutator, except for
two odd entries where it is the commutator.  It is graded symmetric and
invariant.

\begin{theorem}[Cubic Casimir]\label{thm:casimir}
On every finite direct sum of Kac modules, and on every block triangular
indecomposable module built on them,
\BE
C_{ABC}|_R=C^0_{ABC}\,\Tr_R(Y),
\label{eq:factor}
\EE
where $C^0$ does not depend on $R$.
\end{theorem}

\begin{proof}
Components with an odd number of odd indices vanish.  In the even sector,
the triple $\sldeux$ sector vanishes because $\sldeux$
has no cubic invariant. $C_{YYY}$ and $C_{Yhh}$ can be computed from
our knowledge of $(Y,h)$ in each floor. We get
$C_{Yhh}=2(a+1)(y-1)$ and $C_{YYY}=-6(a+1)(y-1)$, or using \eqref{eq:TrY}
$C_{Yhh}=\tfrac12\Tr(Y)$, likewise $C_{YYY}=-\tfrac32\Tr(Y)$.
The odd adjoint $\mathrm{ad}_v$ action mixes $C_{Yuv}$ and $C_{YYY}$
to produce the
variation of $C_{YYu}$ which must vanish. By simple algebra
$C_{Yuv} = -\tfrac38 \Tr(Y)$, $C_{huv} = - \tfrac18 \Tr(Y)$. Other
coefficients follow by $\sldeux$ covariance. Linearity of $\Tr$ and $\STr$
covers composite and triangular modules.
\end{proof}

Highlight 2: This theorem again separates the variables: $C^0_{ABC}$ only depends
on the structure constants, hence the
Casimir tensor is additive over composite modules.

\section{The triangle anomalies}
\label{sec:anomalies}

As first observed for the leptons \cite{Neeman1979,Fairlie1979} and then for
the quarks \cite{NTM1980,DJ1980}, one family of the standard model fills one
lepton Kac quartet and one quark Kac quartet per color,
table~\ref{tab:family}.  The grading $\chi$ is identified with
the chirality ($\chi\gamma_5=1$, with $\gamma_5=+1$ on left states), so the
anomaly coefficients, left minus right, are supertraces.  The even-even-even
components of $C_{ABC}$ can thus be identified with the $\widetilde d_{abc}$
symbols of the electroweak triangles \cite{TMJ2021,TM2020}.

\begin{table}[t]
\centering
\begin{tabular}{l c r r c}
\hline
 & $su(2)$ & $Y$ & $Q$ & $\chi$\\
\hline
\multicolumn{5}{l}{\it leptons: $K(0,0)$,\quad $\Tr(Y)=-4$}\\
$\nu_R$ & singlet & $0$ & $0$ & $-1$\\
$(\nu_L,\,e_L)$ & doublet & $-1$ & $(0,-1)$ & $+1$\\
$e_R$ & singlet & $-2$ & $-1$ & $-1$\\
\hline
\multicolumn{5}{l}{\it quarks: $K(0,\tfrac23)$ for each of 3 colors,\quad $\Tr(Y)=+\tfrac43$}\\
$u_R$ & singlet & $4/3$ & $2/3$ & $-1$\\
$(u_L,\,d_L)$ & doublet & $1/3$ & $(2/3,\,-1/3)$ & $+1$\\
$d_R$ & singlet & $-2/3$ & $-1/3$ & $-1$\\
\hline
\end{tabular}
\caption{One family. The 8 types of Fermions fall in just 2 $\sldu$
  Kac modules $K(0,0)$ and $K(0,\tfrac23)$. The electric charge is
  $Q=\tfrac12(Y+h)=\{u,v\}$. The
Kac label $b$ is the charge of the top state.}
\label{tab:family}
\end{table}

\begin{theorem}[Anomaly cancellation]\label{thm:qft}
Let $R$ be a finite direct sum of Kac modules of $\sldu$, graded by $\chi$,
the color group acting only on the multiplicities.  All triangle anomalies
cancel if and only if $\Tr_R(Y)=0$.
\end{theorem}

\begin{proof}
The $su(2)^3$ coefficient vanishes since $su(2)$ has no cubic invariant.  The
$\hbox{grav}^2\,U(1)$ and $su(3)^2\,U(1)$ coefficients are supertraces of $Y$
on complete Kac modules, and $su(3)^3$ involves their superdimension: all
vanish.  By Theorem~\ref{thm:casimir}, the two remaining cases are
\BE
su(2)^2U(1):\ \STr_R(Yhh)=\STr_R(Y(ef+fe))=\tfrac12\Tr_R(Y),
\\
U(1)^3:\ \STr_R(Y^3)=-\tfrac32\Tr_R(Y).
\EE
\end{proof}

Highlight 3: The calculation of the anomalies in QFT again separates the variables:
the Feynmann triangle only depends
on the spin of the particles and provides the supertrace, the external vectors provide the $(h,e,f,Y)$ matrices. The full calculation is
therefore additive over the different types of Fermions.

In the standard model $\Tr_R(Y)=-4+3\times\tfrac43=0$.
This is the Bouchiat--Iliopoulos--Meyer (BIM) mechanism \cite{BIM1972},
the leptons compensate the quarks and cancel the
Adler--Bell--Jackiw anomalies \cite{Adler1969,BellJackiw1969}.
Assuming that all particles sit in $\sldu$ Kac modules (table~\ref{tab:family}).
therefore implies
that anomalies cancel as a consequence of the 
single condition $\Tr_R(Y)=0$.
Remembering that the electric charge can be defined as $Q=(Y+h)/2$,
the electric charge of the hydrogen atom, quarks $(uud)$ plus electron $(e)$,
is $\Tr_R(Y)/8$. So the condition $\Tr_R(Y)=0$ over a whole family
simply states that the  hydrogen atom is neutral.

\section{Conclusion}
\label{sec:conclusion}

In this letter, we have constructed the ordinary determinant of a supergroup.
In the spirit of the wave--particle complementarity, we have combined the
`classical' Leibniz matrix formula on the body and the `quantum'
$\exp\Tr\log$, a finite polynomial on the soul, using each definition where it
is valid.

Theorem~\ref{thm:det} extends with the same proof to the
other type I superalgebras $\mathfrak{osp}(2/2n)$,
whose even subalgebra also has a one-dimensional center
$\g_0 = [\g_0,\g_0] \oplus \CC\,Y$.
For the type II
superalgebras, for $A(n/n)$ and for the strange series $P(n)$ and $Q(n)$, the
even subalgebra $\g_0$ is semisimple, all traces vanish and $\det_R=1$
unconditionally.

Our results do not change the quantum field theory.  The gauge group
remains the electroweak $SU(2)U(1)$ Lie group of the standard model.
The odd generators are not gauged, and we do not claim that $\sldu$
is a symmetry of the S-matrix.
Yet, the identification of $\gamma_5$ with $\chi$ 
builds the left--right asymmetry of the weak interactions
into the supergroup itself, without mixing
particles and anti--particles, something impossible
in the classic Yang--Mills Lie group formalism.

What is new is the very definition of an ordinary determinant on a
Lie-Kac supergroup, a construction long presumed impossible,
and our geometrization of the BIM
mechanism: a single linear condition $\Tr_R(Y)=0$ removes at
the same time the quantum field theory anomalies and the geometric obstruction
to the multiplicativity of the determinant \eqref{eq:main}.
This realizes the conjecture of
\cite{TM2020} that the anomalies of the standard model play a role
in the exponentiation of the $\sldu$ superalgebra into a supergroup.

\acknowledgments

I thank Peter Jarvis for innumerable discussions.  I used the AI model Claude
(fable-5) to explore ideas and calculations and to polish the text.
This research was supported by the Intramural Research Program of the National
Institutes of Health (NIH).  The contributions of the NIH authors are
considered Works of the United States Government.  The findings and conclusions
presented in this paper are those of the author and do not necessarily reflect
the views of the NIH or the U.S. Department of Health and Human Services.

\bibliographystyle{JHEP}
\bibliography{shortdet1}

\end{document}